\documentclass[aps,prd,10pt,superscriptaddress,twocolumn,amsmath,amssymb,floatfix]{revtex4-1}

\usepackage{amsmath}
\usepackage{graphicx}
\graphicspath{{./}{figures/}}
\usepackage{color}
\usepackage{dcolumn}
\usepackage{bm}
\usepackage{slashed}
\usepackage{booktabs}
\usepackage{hyperref}
\usepackage[percent]{overpic}

\newcommand{\eqs}[1]{Eqs. (\ref{#1})}
\newcommand{\eq}[1]{Eq. (\ref{#1})}
\newcommand{\meq}[1]{(\ref{#1})}
\newcommand{\be}{\begin{equation}}
\newcommand{\ee}{\end{equation}}
\newcommand{\eqn}{&=&}
\newcommand{\non}{\nonumber \\}

\newcommand{\dd}{{\rm d}}
\newcommand{\Ord}{\mathcal{O}}

\begin{document}

\title{Neutron Stars with a Nonminimally Coupled Massive Two-Form Field}

\author{Shuaihui Liang}
\affiliation{Department of Physics, Key Laboratory of Low Dimensional Quantum Structures and
Quantum Control of Ministry of Education, and Synergetic Innovation Center for Quantum Effects and Applications, Hunan Normal
University, Changsha, Hunan 410081, P. R. China}

\author{Xiongjun Fang}
\email[Xiongjun Fang: ]{fangxj@hunnu.edu.cn}
\affiliation{Department of Physics, Key Laboratory of Low Dimensional Quantum Structures and
Quantum Control of Ministry of Education, and Synergetic Innovation Center for Quantum Effects and Applications, Hunan Normal
University, Changsha, Hunan 410081, P. R. China}

\author{Jiliang Jing}
\affiliation{Department of Physics, Key Laboratory of Low Dimensional Quantum Structures and
Quantum Control of Ministry of Education, and Synergetic Innovation Center for Quantum Effects and Applications, Hunan Normal
University, Changsha, Hunan 410081, P. R. China}

\begin{abstract}
We study the mass--radius relation and equilibrium branches of static, spherically symmetric neutron stars with a massive two-form field nonminimally coupled to curvature. For the stronger couplings considered, the maximum equilibrium mass increases with the coupling strength and modestly exceeds the value predicted by general relativity (GR). In a benchmark model at fixed coupling, the nontrivial two-form branch remains close to the GR sequence in the mass--radius plane. As the central pressure increases, this branch bifurcates from the GR sequence and rejoins it below the central pressure of the maximum-mass GR star. Nodeless static zero modes on GR stellar backgrounds predict both endpoint pressures, and independent nonlinear shooting calculations confirm that a single nontrivial branch connects the two endpoints. We characterize the two-form amplitude by the magnitude of the leading coefficient in its regular expansion about the stellar center. Near each endpoint, a weakly nonlinear expansion predicts that this amplitude grows as the square root of the central-pressure offset from that endpoint. At both endpoints, the predicted slope of the squared amplitude with respect to this pressure difference agrees well with independent local fits to the nonlinear solutions. These results show that a distinct branch of neutron-star equilibria can bifurcate from and rejoin the GR sequence even when its mass--radius relation remains close to that of GR.
\end{abstract}

\maketitle

\section{Introduction}
\label{sec:introduction}

Neutron stars provide a natural setting for studying gravity in the strong-field regime \cite{Will2014,Berti2015}. Their equilibrium structure depends on both the equation of state (EOS) of dense matter and the gravitational field equations \cite{LattimerPrakash2001,Olmo2020}. Neutron-star mass and radius measurements \cite{OzelFreire2016,Fonseca2021,Dittmann2024NICER} and gravitational-wave observations of binary neutron-star mergers \cite{Abbott2018GW170817EOS} provide complementary constraints on the EOS \cite{Lattimer2021}. For a given EOS, an additional field coupled
to gravity can modify the stellar interior, the mass--radius relation, and the maximum mass \cite{Olmo2020}. In theories that admit the stellar solutions of general relativity (GR) when the additional field vanishes, it is also natural to ask whether equilibrium
branches with a nonzero field join the GR sequence.

We consider a massive antisymmetric two-form field $B_{\mu\nu}$ nonminimally coupled to gravity. Curvature couplings of two-form fields have been studied in cosmology \cite{KoivistoMotaPitrou2009}, and more general derivative self-interactions have been constructed for massive two-forms \cite{Heisenberg2020GeneralizationOf}. Our model uses the standard Kalb--Ramond-type kinetic term built from the three-form field strength
\cite{KalbRamond1974,Berche2022ClassicalKalb}. It includes a quartic self-interaction \cite{Hell2022} and a coupling of the invariant $X=B_{\mu\nu}B^{\mu\nu}$ to the Ricci scalar $R$ \cite{HellObata2026}. We study static, spherically symmetric stars
in the purely magnetic sector. For the potential considered here, finite ADM mass requires $X\to 0$ at spatial infinity, as shown in Sec.~III\,C, although the field can remain nonzero outside the stellar surface. The GR equilibrium sequence is recovered when $B_{\mu\nu}$ vanishes everywhere.

Studies of compact stars with Kalb--Ramond fields have examined the Buchdahl compactness bound \cite{ChakrabortySenGupta2018} and anisotropic stellar models with Finch--Skea geometry \cite{Sokoliuk2023}. Spontaneous scalarization provides a familiar example of a nontrivial stellar branch bifurcating from the GR sequence \cite{DamourEspositoFarese1993,Damour1996TensorScalar,Harada1998,Doneva2024SpontaneousScalarization}. The onset of neutron-star scalarization has been studied for realistic
EOSs \cite{MotaharEtAl2017} and for scalar fields coupled to curvature through the Ricci scalar or the Gauss--Bonnet invariant \cite{Ventagli2021,Doneva2018NeutronStar}. Mechanisms for spontaneous field growth have also been explored for vector and more general $p$-form fields \cite{Ramazanoglu2017,Ramazanoglu2019pform}, including models with curvature couplings \cite{Ramazanoglu2019SpontaneousTensorization,Annulli2019ElectromagnetismAnd}.
Neutron-star solutions with nontrivial vector fields have been constructed in generalized Proca and other vector--tensor theories \cite{KaseMinamitsujiTsujikawa2020,LuoLiYu2026}. For a purely conformal coupling between the vector field and matter, Minamitsuji found that the same branch of nodeless vectorized stars joins the GR sequence at both low and high densities \cite{Minamitsuji2020SpontaneousVectorization}. For the two-form field considered here, we examine whether a nontrivial branch can bifurcate from the GR sequence and rejoin it at a higher central pressure while the curvature coupling is held fixed. We further investigate whether perturbation theory predicts the central pressures
at both endpoints and the scaling of the field amplitude near each.

Using the APR4 EOS \cite{APR4}, we construct neutron-star equilibrium sequences at curvature couplings $\xi=75,100,150,200$ and compare their radial profiles and mass--radius relations with those of GR. For $\xi=100,150,200$, the maximum equilibrium masses exceed the GR value. For the $\xi=75$ benchmark, the nontrivial branch remains close to GR in the mass--radius plane, yet joins the GR sequence at two distinct central pressures. A static zero-mode analysis on GR stellar backgrounds relates these two endpoints to the nonmonotonic dependence of the critical coupling on central pressure. A weakly nonlinear expansion further predicts the square-root scaling of the field amplitude and its coefficient near each endpoint. Both predictions agree well with independent nonlinear calculations.

The paper is organized as follows. Section~\ref{sec:theory} introduces the action and covariant field equations for the massive two-form model. Section~\ref{sec:basic} presents the static, spherically symmetric stellar equations, boundary conditions, and numerical shooting method. In Sec.~\ref{sec:results}, we compare the radial profiles and mass--radius relations of the two-form configurations with their GR counterparts. In Sec.~\ref{sec:bifurcation}, we use static zero modes to locate candidate bifurcation points and a weakly nonlinear expansion to determine the field amplitude near each endpoint. Section~\ref{sec:conclusion} summarizes the results. Details of the center expansion, exterior asymptotics, numerical conventions, and weakly nonlinear backreaction are given in the appendices. In this paper, we use geometric units $G=c=1$, with $\kappa=8\pi$.

\section{Nonminimally Coupled Massive Two-Form Theory}
\label{sec:theory}

We consider a phenomenological theory of a massive two-form field $B_{\mu\nu}$ nonminimally coupled to the Ricci scalar $R$ \cite{KoivistoMotaPitrou2009,HellObata2026}. The action is
\begin{eqnarray}
\label{action}
	S = \int d^4x \sqrt{-g}\left[
	\frac{1+\xi X}{2\kappa}R
	-\frac{H^2}{12}-V(X)\right]+S_m,
\end{eqnarray}
where $X\equiv B_{\mu\nu}B^{\mu\nu}$, $H^2\equiv H_{\mu\nu\rho}H^{\mu\nu\rho}$ and the three-form field strength is defined by
\begin{eqnarray}
	H_{\mu\nu\rho} \eqn 3\nabla_{[\mu}B_{\nu\rho]} 
	=\nabla_\mu B_{\nu\rho}+\nabla_\nu B_{\rho\mu}+\nabla_\rho B_{\mu\nu}.
\end{eqnarray}
Here $\xi$ is the nonminimal coupling constant, and $S_m$ is the action for matter minimally coupled to the metric. The potential takes the form \cite{Hell2022},
\begin{eqnarray}
	V(X)=\frac{m_B^2}{2}X+\frac{\beta}{4}X^2,
	\quad
	V_X\equiv\frac{\dd V}{\dd X}=\frac{m_B^2}{2}+\frac{\beta}{2}X.
\label{eq:potential_X}
\end{eqnarray}
where $m_B$ is a mass parameter, and $\beta$ is the quartic self-coupling. We take $m_B^2>0$ and $\beta>0$. For the purely magnetic configurations considered below, only spatial components of $B_{\mu\nu}$ are nonzero, so $X\ge 0$. The potential is therefore minimized at $B_{\mu\nu}=0$ within this sector. We impose this zero-field configuration at spatial infinity.

Varying the action with respect to the metric yields the field equation
\begin{eqnarray}
	(1+\xi X)G_{\mu\nu}
	&+& \xi\left(g_{\mu\nu}\Box-\nabla_\mu\nabla_\nu\right)X
	+2\xi R B_{\mu\alpha}B_\nu{}^\alpha \non
	&=& \kappa\left(T_{\mu\nu}^{(m)}+T_{\mu\nu}^{(B)}\right),
\label{eq:einstein_cov}
\end{eqnarray}
where $\Box\equiv \nabla_\mu\nabla^\mu$, $T_{\mu\nu}^{(m)}$ is the energy--momentum tensor of matter, and
\begin{eqnarray}
	T_{\mu\nu}^{(B)} &=&
	\frac{1}{2}H_{\mu\alpha\beta}H_\nu{}^{\alpha\beta}
	-g_{\mu\nu}\left(\frac{H^2}{12}+V\right) \non
	&& +4V_XB_{\mu\alpha}B_\nu{}^\alpha. 
\label{eq:twoform_stress}
\end{eqnarray}
Varying the action with respect to $B_{\mu\nu}$ gives
\begin{eqnarray}
	\nabla_\lambda H^{\lambda\mu\nu}
	=4V_XB^{\mu\nu}-\frac{2\xi}{\kappa}RB^{\mu\nu}.
	\label{eq:B_cov}
\end{eqnarray}

The trace of \eq{eq:einstein_cov} reads
\begin{eqnarray}
	-(1-\xi X)R+3\xi\Box X
	=\kappa\left(T^{(m)}+T^{(B)}\right),
\label{eq:trace_cov}
\end{eqnarray}
where
\begin{eqnarray}
	T^{(B)}\equiv g^{\mu\nu}T_{\mu\nu}^{(B)}=\frac{1}{6}H^2-4V+4V_XX,
\label{eq:twoform_trace}
\end{eqnarray}
and $T^{(m)}=g^{\mu\nu}T_{\mu\nu}^{(m)}$. For the potential \eq{eq:potential_X} we have
$-4V+4V_X X=\beta X^2$, hence the mass term cancels from $T^{(B)}$. In the spherical reduction below, we use the trace equation to eliminate $R$ from the two-form field equation.

The minimally coupled matter energy--momentum tensor satisfies
\begin{eqnarray}
	\nabla_\mu T^{(m)\mu}{}_\nu=0.
\end{eqnarray}

\section{Static Stellar Structure}
\label{sec:basic}

\subsection{Stellar Structure Equations}

We consider a static, spherically symmetric spacetime with the metric
\begin{eqnarray}
	d s^2=-e^{2\nu(r)} dt^2+e^{2\lambda(r)} dr^2
	+r^2 d\Omega^2,
\label{eq:metric}
\end{eqnarray}
where $d\Omega^2=d\theta^2+\sin^2\theta\,d\varphi^2$. The stellar matter is modeled as a static perfect fluid, with energy--momentum tensor
\begin{eqnarray}
	T_{\mu\nu}^{(m)}=(\rho+p)U_\mu U_\nu+pg_{\mu\nu},
\end{eqnarray}
where $U^\mu=(e^{-\nu},0,0,0)$ is the fluid four-velocity. The energy density $\rho$ and the pressure $p$ are
related by an equation of state $\rho=\rho(p)$. For the two-form field, we adopt the purely magnetic ansatz
\begin{eqnarray}
	B_{\theta\phi}=v(r)\sin\theta,
\end{eqnarray}
with all other independent components vanishing. For this ansatz, $X$ depends only on $r$. The relevant quantities are
\begin{eqnarray}
	X \eqn \frac{2v^2}{r^4},	\label{eq:X_derivatives}	\\
	\Box X \eqn e^{-2\lambda} \left[X''+\left(\nu'-\lambda'+\frac2r\right)X'\right],	\\
	H^2 \eqn \frac{6(v')^2}{r^4}e^{-2\lambda}.	\label{eq:boxX_H2}
\end{eqnarray}

Using these relations, the $tt$ and $rr$ components of the metric field equation reduce to
\begin{eqnarray}
	0 \eqn (1+\xi X)
	\left(\frac{2\lambda'}{r}+\frac{e^{2\lambda}-1}{r^2}\right) \non
	&& -\xi \left[X''+\left(\frac2r-\lambda'\right)X'\right] \non
	&& -\kappa e^{2\lambda}\left[\rho+\frac{(v')^2}{2r^4}e^{-2\lambda}
	+m_B^2\frac{v^2}{r^4}+\beta\frac{v^4}{r^8}	\right],
\label{eq:Ett}
\end{eqnarray}
and
\begin{eqnarray}
	0 \eqn (1+\xi X)
	\left(\frac{2\nu'}{r}-\frac{e^{2\lambda}-1}{r^2}\right)
	+\xi\left(\nu'+\frac2r\right)X' \non
	&& -\kappa e^{2\lambda}
	\left[p-m_B^2\frac{v^2}{r^4}-\beta\frac{v^4}{r^8}\right]
	-\frac{\kappa(v')^2}{2r^4}.
\label{eq:Err}
\end{eqnarray}
The trace equation takes the form
\begin{eqnarray}
	0 \eqn -(1-\xi X)R	+3\xi e^{-2\lambda}
	\left[X''+\left(\nu'-\lambda'+\frac2r\right)X'\right] \non
	&&-\kappa\left[3p-\rho+\frac{(v')^2}{r^4}e^{-2\lambda}
	+\frac{4\beta v^4}{r^8}\right].
\label{eq:Etr}
\end{eqnarray}
The $\theta\phi$ component of the two-form field equation gives
\begin{eqnarray}
	0 \eqn v''+\left(\nu'-\lambda'-\frac2r\right)v' \non
	&& -2e^{2\lambda}\left(m_B^2+\frac{2\beta v^2}{r^4} 
	-\frac{\xi R}{\kappa}\right)v.
\label{eq:Etwoform}
\end{eqnarray}
Radial matter conservation gives
\begin{eqnarray}
	p'=-(\rho+p)\nu'.
\label{eq:Econ}
\end{eqnarray}

For a specified EOS $\rho=\rho(p)$, \eqs{eq:Ett}-\meq{eq:Econ} determine $\nu'$, $\lambda'$, $p'$, $v''$ simultaneously at each radius, together with the auxiliary quantity $R$, wherever the algebraic system is nonsingular. For numerical integration, we introduce 
\begin{eqnarray}
	e^{-2\lambda}=1-\frac{2m}{r},	\qquad
	u=\frac{v}{r^2},	\qquad	 w=u'.
\label{eq:numerical_definitions}
\end{eqnarray}
and evolve the first-order system in the variables
\begin{eqnarray}
	\boldsymbol{y}(r)=\{p,m,\nu,u,w\}.
\end{eqnarray}
The boundary conditions for this first-order system are specified below.

\subsection{Central Regularity and Surface Matching}

We require the stellar center to be smooth, with finite curvature and regular matter and two-form fields. The metric and fluid variables then admit the expansions
\begin{eqnarray}
	\lambda(r) \eqn \lambda_2r^2+\Ord(r^4), \\
	\nu(r) \eqn \nu_c+\nu_2r^2+\Ord(r^4), \\
	p(r) \eqn p_c+p_2r^2+\Ord(r^4).
\end{eqnarray}
The mass function consequently behaves as $m(r)=\lambda_2r^3+O(r^5)$. Assuming $v \propto r^n$, finiteness of $X=2v^2/r^4$ at the center requires $n\ge 2$. Substituting this behavior into \eq{eq:Etwoform} and retaining the lowest-order terms near $r=0$ gives $n(n-3)=0$. The nontrivial regular solution therefore has $n=3$ and $v(r)=\Ord(r^3)$, yielding
\begin{eqnarray}
	u(r)=u_1r+u_3r^3+\Ord(r^5),	\qquad	u_1\equiv u'(0).
\label{eq:center_u}
\end{eqnarray}

At fixed central pressure, $u_1$ is the only free central parameter of the two-form field, which is used as the shooting parameter. The remaining expansion coefficients are determined by the field equations and are given in Appendix~\ref{app:center}. The constant $\nu_c$ represents the freedom to rescale the time coordinate and is fixed by imposing $\nu(\infty)=0$.

The stellar radius $R$ is defined by the vanishing of the fluid pressure, $p_{in}(R)=0$. We assume that the stellar surface carries neither a thin shell nor a localized two-form source, and match the interior and exterior solutions continuously,
\begin{eqnarray}
	m_{\rm in}(R) = m_{\rm ext}(R),&& \quad
	\nu_{\rm in}(R) = \nu_{\rm ext}(R), \non
	u_{\rm in}(R) = u_{\rm ext}(R),&& \quad
	w_{\rm in}(R) = w_{\rm ext}(R).
\end{eqnarray}
Here the subscripts ``in" and ``ext" denote the interior and exterior solutions, respectively. These surface values provide the initial data for the exterior equations, with $p_{ext}=\rho_{ext}=0$.

\subsection{Asymptotic Boundary Conditions}

The two-form field extends beyond the stellar surface, so the total gravitational mass is determined by the asymptotic value of the mass function, $M=\lim_{r\to\infty}m(r)$, rather than its surface value $m(R)$. We impose asymptotic flatness and normalize the time coordinate by requiring $\nu(\infty)=0$.

{
To determine the allowed asymptotic behavior of the two-form field, we assume that $X\to X_\infty$ and that $u'$ and $u''$ vanish at spatial infinity. Under asymptotic flatness, Eq.~(16) gives 
\begin{eqnarray}
    \lim_{r\to\infty}\frac{m'(r)}{r^2}=\frac{\kappa V(X_\infty)}{2(1+\xi X_\infty)}.
\end{eqnarray}
For the potential considered here, $V(X_\infty)>0$ for any $X_\infty>0$, which would cause the mass function to diverge. A finite ADM mass therefore requires $X_\infty=0$.
}

In the far region, the two-form amplitude is small, and its contribution to the metric field equation begins at quadratic order in the amplitude. The leading-order two-form equation can therefore be evaluated on a Schwarzschild background. We define
\begin{eqnarray}
	f(r)\equiv1-\frac{2M}{r},	\qquad
	\mu\equiv\sqrt{2m_B^2}.
\end{eqnarray}
On this background, the linearized equation for $u$ reads
\begin{eqnarray}
	f u''+\left(\frac{2}{r}-\frac{2M}{r^2}\right)u' -\left(\mu^2+\frac{2}{r^2}-\frac{8M}{r^3}\right)u=0.
\label{eq:schw_linear_u}
\end{eqnarray}
Two independent solutions take the asymptotic forms
\begin{eqnarray}
	u_-(r)&\sim e^{-\mu r}r^{-1-\mu M}
	\left[1+O(r^{-1})\right], \\
	u_+(r)&\sim e^{+\mu r}r^{-1+\mu M}
	\left[1+O(r^{-1})\right].
\end{eqnarray}
The stellar mass $M$ modifies the power-law factors but leaves the exponential rates $\pm\mu$ unchanged.   Writing $u=C_-u_-+C_+u_+$, the zero-field asymptotic condition excludes the growing solution and requires $C_+=0$. Higher-order asymptotic coefficients and the leading metric corrections are given in Appendix~\ref{app:asymptotic}.

To implement the asymptotic condition numerically, we neglect the $M$-dependent terms in \eq{eq:schw_linear_u} as a far-zone approximation and construct a fitting basis from the resulting equation. The two independent solutions of the resulting equation are
\begin{eqnarray}
	\phi_-(r)=\frac{(\mu r+1)e^{-\mu r}}{r^2},	\quad
	\phi_+(r)=\frac{(\mu r-1)e^{+\mu r}}{r^2}.
\label{eq:negMphi}
\end{eqnarray}
Over a finite far-zone window, we fit the numerical solution as $u(r)\simeq A_-\phi_-(r)+A_+\phi_+(r)$, and adjust the shooting parameter to suppress the growing component, so that $u$ approximately follows $A_-\phi_-$ within the window. This approximation neglects the mass-dependent power-law corrections. Since residual growing-mode contamination is exponentially amplified during outward integration, we assess the matching over finite windows and check its sensitivity to the window location and width.

\subsection{Shooting Method}

For a specified EOS and fixed values of $\xi,m_B^2,\beta$, and central pressure $p_c$, we solve the boundary-value problem by shooting on the central field parameter $u_1=u'(0)$. For each trial $u_1$, the integration is initialized at a small radius $r_{\rm start}>0$ using the center expansion in Appendix~\ref{app:center}, with the temporary choice $\nu_c=0$.

We integrate the interior equations outward until the pressure reaches a small positive tolerance, giving a numerical approximation to the surface defined by $p(R)=0$. At this radius, the values of $(m,\nu,u,w)$ are carried into the exterior integration, with $p=\rho=0$. The exterior equations are then integrated into the far region. To remove the asymptotic growing mode of the exterior solution, we adjust $u_1$ using the matching procedure described above. The asymptotic coefficients and numerical conventions are given in Appendices~\ref{app:asymptotic} and \ref{app:numerics}, respectively.

We use the APR4 (AP4) EOS \cite{APR4}, reconstructed from the analytical representation of G\"ung\"or and Ek\c{s}i \cite{GungorEksi2011}. For a representative equilibrium sequence, we choose the reference parameters
\begin{equation}
	\xi=150,\qquad
	m_B^2=10^{-4}\,{\rm km}^{-2},
	\qquad
	\beta=1\,{\rm km}^{-2},
\label{eq:benchmark}
\end{equation}

To examine the dependence on the curvature coupling, we construct equilibrium sequences for
\begin{equation}
	\xi=75,\ 100,\ 150,\ 200,
	\label{eq:xi_scan}
\end{equation}
with $m_B^2$ and $\beta$ fixed at their reference values. For each coupling, the central pressure $p_c$ is varied to generate the corresponding sequence. Comparing these sequences probes the dependence of stellar structure on the curvature coupling. The $\xi=100, 150, 200$ sequences illustrate more pronounced structural changes.

At the reference value $m_B^2=10^{-4}\,{\rm km}^{-2}$, the line $\xi=75$ intersects the zero-mode boundary at two central pressures. We use this case in Sec. V to examine how the nonlinear equilibrium branch connects the two onset points.

To examine the dependence of the linear onset on $m_B^2$, we additionally compute the zero-mode boundary for $m_B^2=5\times10^{-5}\,\mathrm{km}^{-2}$ and $2\times10^{-4}\,\mathrm{km}^{-2}$, and compare these boundaries with that at the reference value $10^{-4}\,\mathrm{km}^{-2}$. These additional mass values are used only in the linear analysis.

\section{Equilibrium Configurations}
\label{sec:results}

We now present the equilibrium neutron-star solutions obtained in the massive two-form model. We first use APR4 to examine how the additional two-form field modifies the internal stellar structure, and then study the corresponding changes in the mass--radius relation as the curvature coupling $\xi$ is varied.

\subsection{Representative radial profiles}

\begin{figure*}[!t]
\centering
\includegraphics[width=0.75\textwidth]{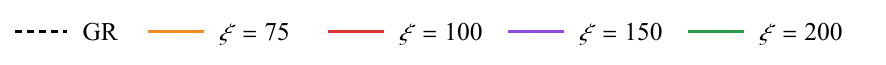}\\[-0.2ex]
\includegraphics[width=0.482\textwidth]{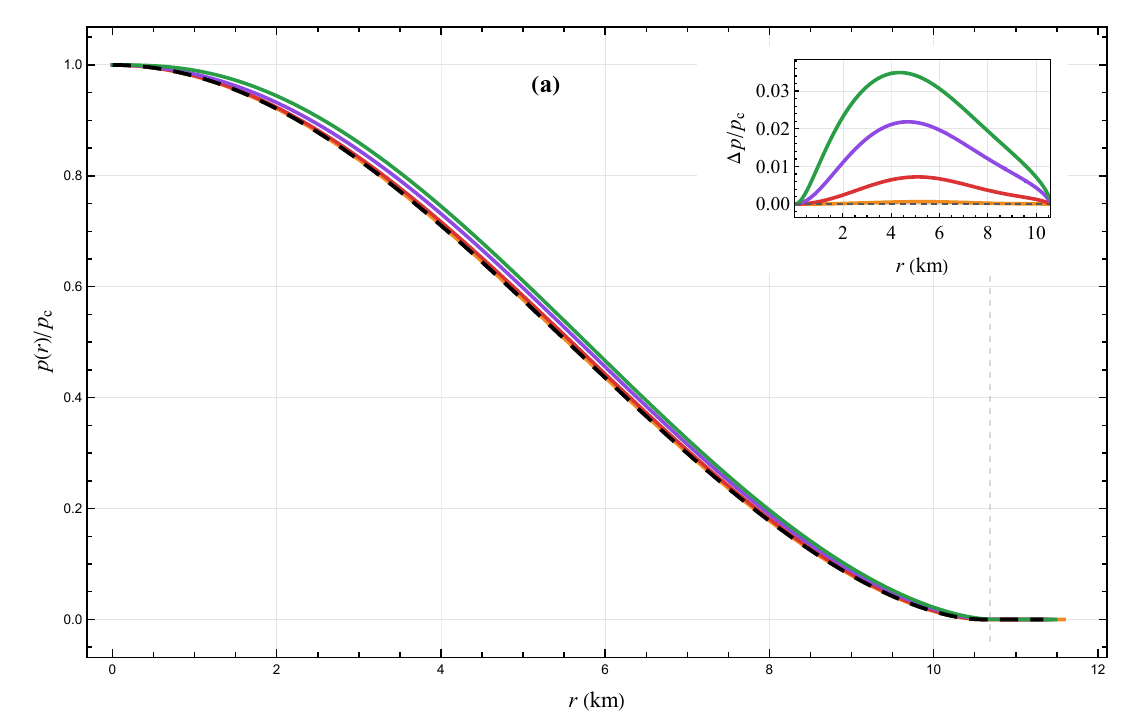}\hfill
\includegraphics[width=0.482\textwidth]{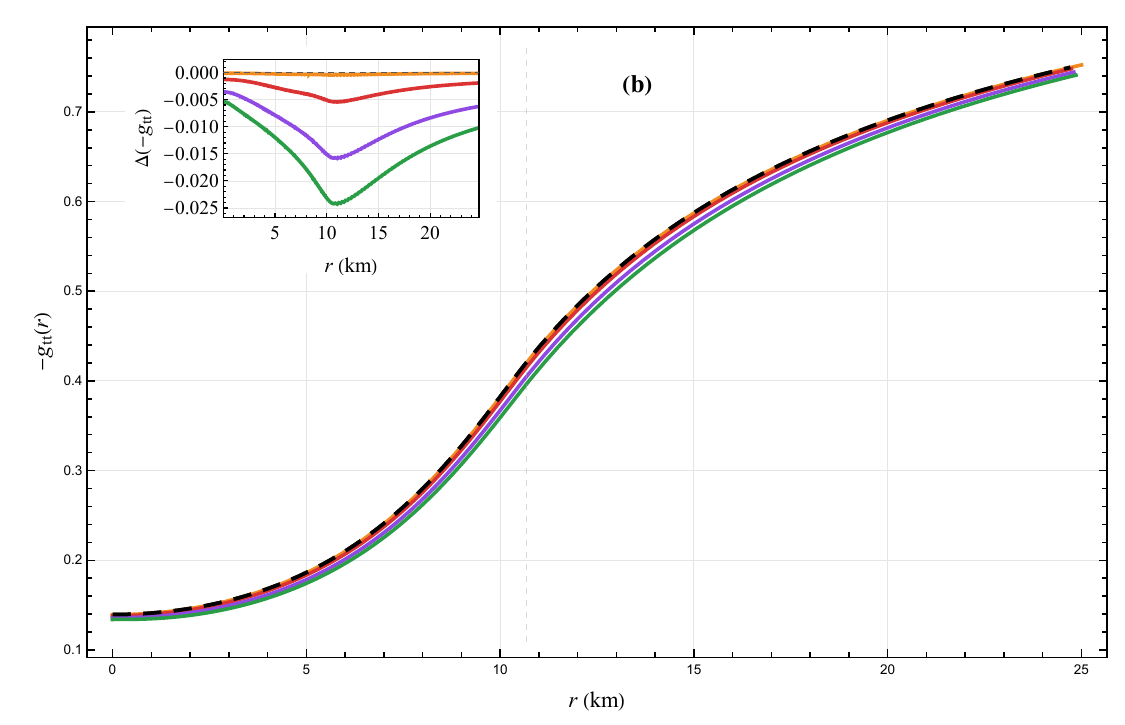}\\[0.9ex]
\includegraphics[width=0.482\textwidth]{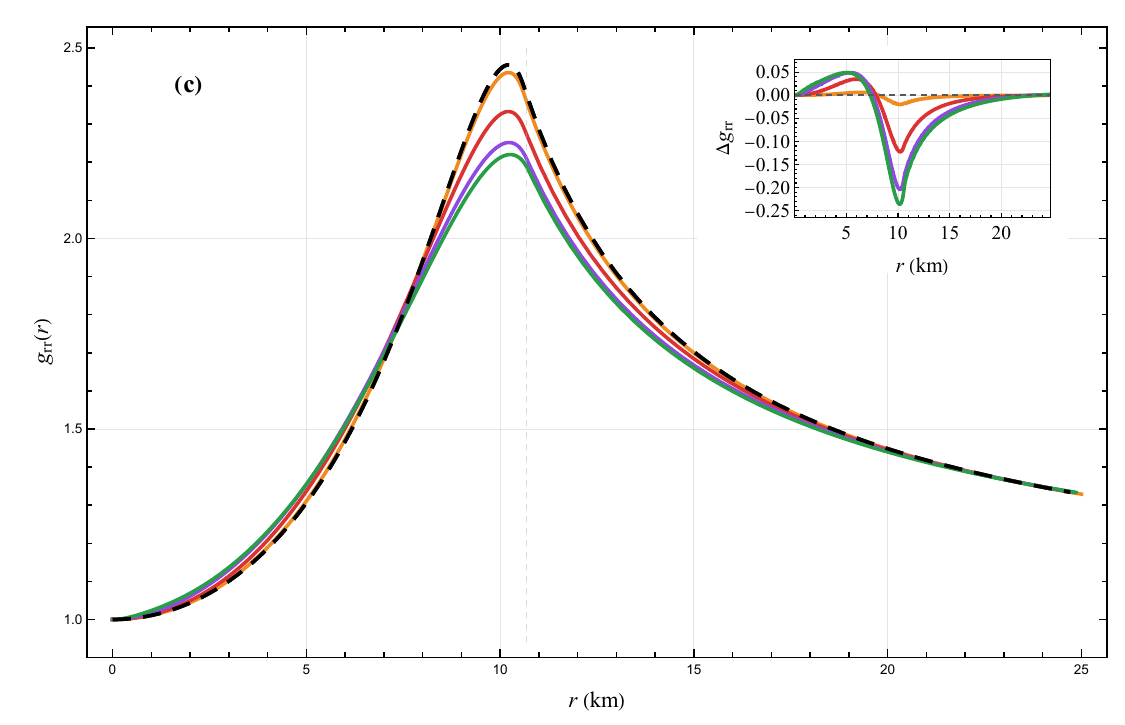}\hfill
\includegraphics[width=0.482\textwidth]{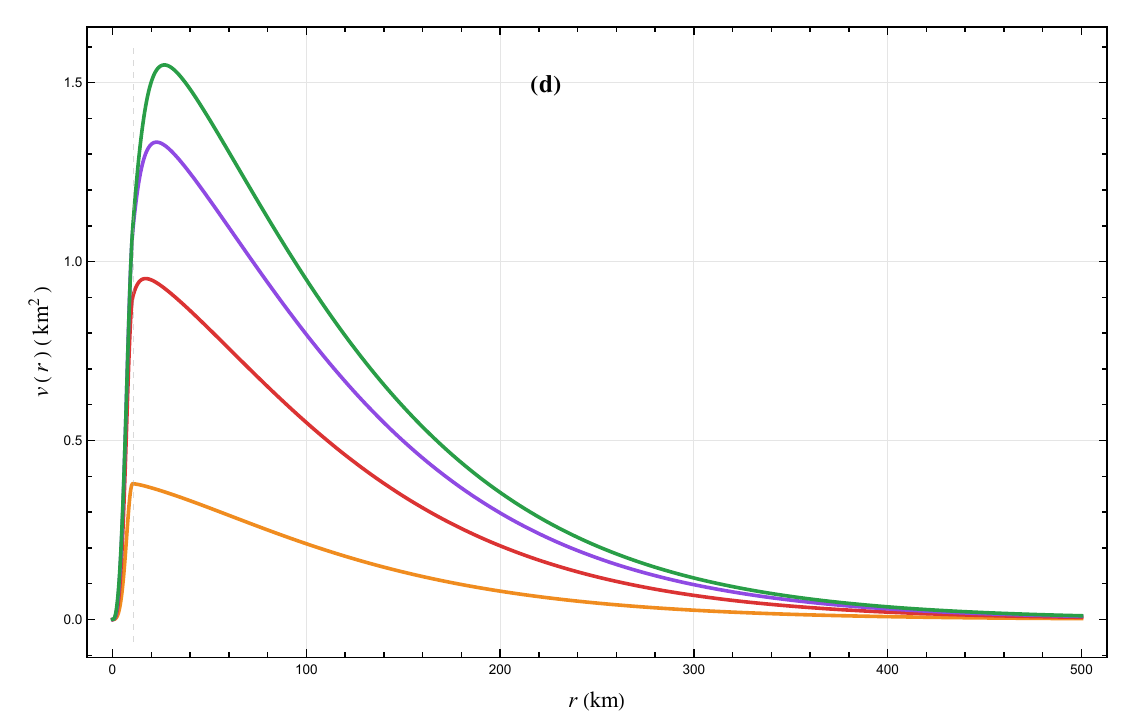}
\caption{Radial profiles of APR4 neutron stars at the common dimensionless central pressure $\bar p_c=0.120$, with $m_B^2=10^{-4}\,\mathrm{km}^{-2}$ and $\beta=1\,\mathrm{km}^{-2}$. Panels (a)--(c) show the normalized pressure $p(r)/p_c$ and the metric components $-g_{tt}(r)$ and $g_{rr}(r)$, respectively. The insets show the corresponding deviations from GR, defined by $\Delta Q=Q_\xi-Q_{\rm GR}$. The pressure difference is evaluated within the common stellar interior. Panel (d) shows the radial profile of the two-form field $v(r)$, including its decay in the vacuum exterior. Vertical dashed lines mark the GR stellar radius, and horizontal dashed lines in the insets indicate zero deviation.}
\label{fig:apr4_profiles}
\end{figure*}

Fig.~\ref{fig:apr4_profiles} compares the radial profiles of a GR neutron star with those of two-form configurations at curvature couplings $\xi=75,100,150,200$. All configurations have the same APR4 equation of state and dimensionless central pressure $\bar p_c=0.120$, allowing a direct comparison at fixed central pressure. The metric and pressure profiles are regular throughout the stellar interior. For $\xi=75$, both closely follow their GR counterparts. As $\xi$ increases across the four values shown, the peak of $g_{rr}$ decreases and the stellar surface, where the pressure vanishes, moves to a slightly larger radius. The insets in panels (a)--(c) show the deviations of the pressure and metric components from their GR counterparts. We normalize the pressure difference by the common central pressure $p_c$ because the local GR pressure vanishes at the stellar surface.

Fig.~\ref{fig:apr4_profiles}(d) shows the radial function $v(r)$ of the magnetic two-form field, defined by $B_{\theta\phi}=v(r)\sin\theta$. The numerical integration uses
$u(r)=v(r)/r^2$. For $\xi=75$, the two-form field is nonzero even though the metric and pressure profiles closely follow their GR counterparts. At the chosen central pressure, the amplitude of $v(r)$ increases as $\xi$ increases from 75 to 200. For all four couplings, $v(r)$ is continuous across the stellar surface and decays to zero at large radii.

\subsection{Mass--radius relation}
\begin{figure*}[!t]
\centering
\includegraphics[width=0.94\textwidth]{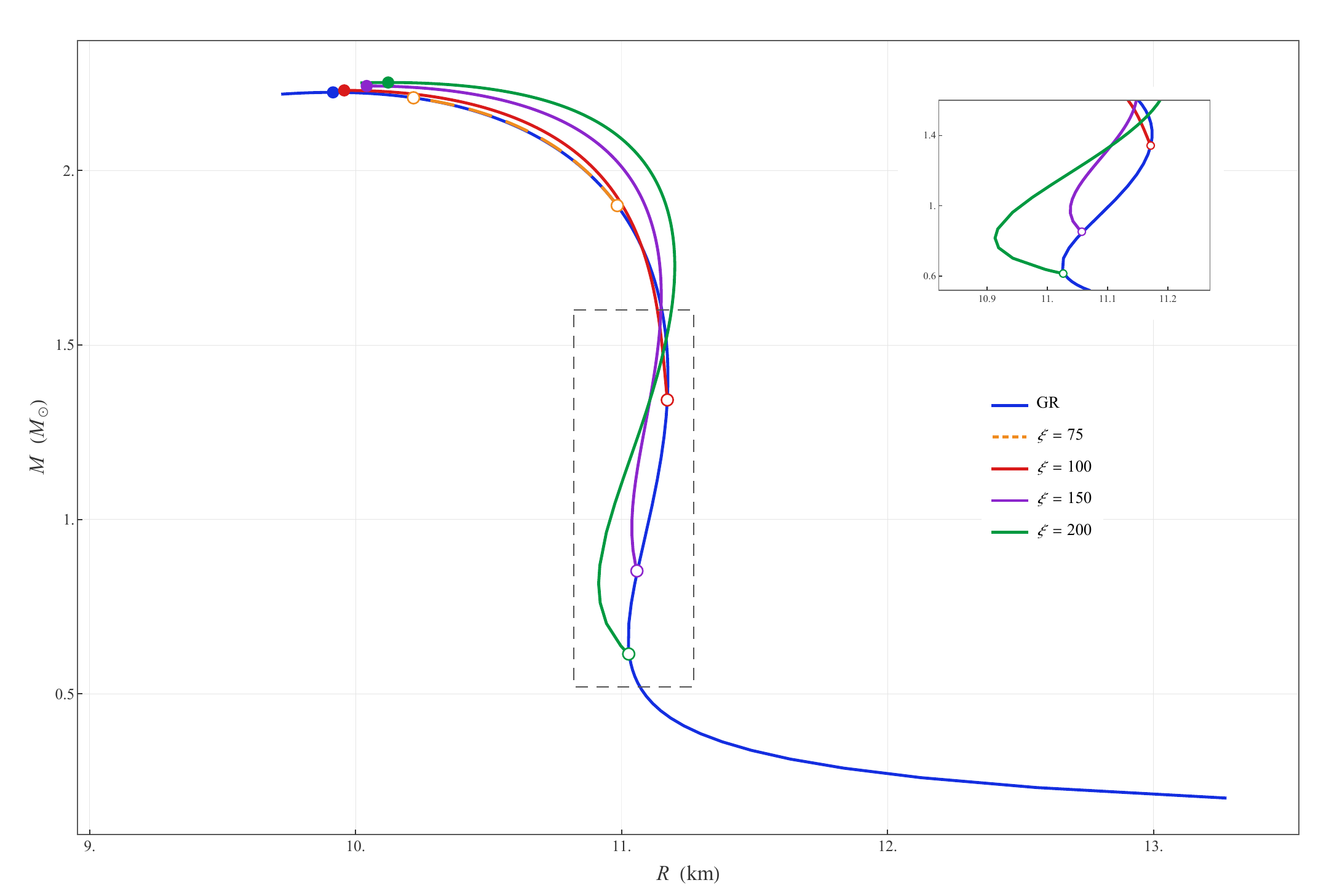}
\caption{Mass--radius relations for APR4 neutron stars in GR and in the massive two-form model, with $m_B^2=10^{-4}\,\mathrm{km}^{-2}$ and $\beta=1\,\mathrm{km}^{-2}$. The orange dashed curve represents the $\xi=75$ branch, which remains close to the GR sequence. Open circles mark the two endpoints of the $\xi=75$ branch and the low-pressure endpoints of the $\xi=100,150,200$ branches. Filled circles indicate the maximum-mass configurations of the GR and $\xi=100,150,200$ sequences. The inset enlarges the region enclosed by the dashed rectangle, showing the low-pressure endpoints of the three stronger-coupling branches.}
\label{fig:apr4_xi_scan}
\end{figure*}

Fig.~\ref{fig:apr4_xi_scan} compares the mass--radius relations for APR4 neutron stars in GR and in the massive two-form model. For $\xi=100,150,200$, deviations from the GR sequence are particularly evident at the high-mass end. The maximum mass on each of these branches is slightly higher than the GR value. As $\xi$ increases across the three values, the maximum mass increases and the corresponding central pressure decreases.

For $\xi=75$, the nontrivial two-form branch meets the GR sequence at two central pressures and remains close to it in the mass--radius plane between these points. The higher of the two pressures is still below the central pressure of the maximum-mass GR configuration. In Sec.~\ref{sec:bifurcation}, we examine these two points through a static bifurcation analysis.

\section{Static Bifurcation Analysis}
\label{sec:bifurcation}

The nonlinear solutions in Sec.~\ref{sec:results} show that a nontrivial two-form branch can meet the GR sequence at two distinct central pressures. We determine the candidate endpoint pressures by solving for static zero modes on GR stellar backgrounds. A weakly nonlinear expansion then gives the scaling of the two-form amplitude near each endpoint. We compare both predictions with the nonlinear branch at $\xi=75$.

\subsection{Static zero mode and critical boundary}
\label{subsec:zero_mode}

On the GR branch, $u=v=0$, and the background Ricci scalar takes the form $R_0=\kappa(\rho_0-3p_0)$. The two-form amplitude tends to zero at each endpoint where the nontrivial branch joins the GR sequence continuously. At fixed central pressure, corrections to the metric and fluid variables begin at second order in the amplitude. We can therefore evaluate the linearized two-form equation on the corresponding GR stellar background. Similar linear analyses have been used to locate the onset of neutron-star scalarization \cite{Harada1997StabilityAnalysis,MotaharEtAl2017,Ventagli2021}.

We expand the radial two-form function as $v(r)=a\Psi(r)+\Ord(a^3)$ and normalize the regular solution at the center by $\Psi(r)=r^3+\Ord(r^5)$. This normalization gives $a=u_1$ at leading order. Defining $P_0=e^{\nu_0-\lambda_0}/r^2$ and $W_0=e^{\nu_0+\lambda_0}/r^2$, we obtain
\begin{eqnarray}
	-\left(P_0\Psi'\right)'+2W_0\left[m_B^2-\xi(\rho_0-3p_0)\right]\Psi
	=0.
\label{eq:zero_mode_selfadjoint}
\end{eqnarray}
The quartic coupling $\beta$ does not enter this linear equation, so the critical central pressures determined by the static zero-mode condition are independent of $\beta$.

The zero mode must be regular at the center and match the purely decaying massive solution in the Schwarzschild exterior. If $Y_-(r)=\Psi_-'(r)/\Psi_-(r)$ denotes the logarithmic derivative of that exterior mode, the stellar-surface condition is
\begin{eqnarray}
	F_R\equiv\Psi'(R)-Y_-(R)\Psi(R)=0.
\label{eq:zero_mode_robin}
\end{eqnarray}
For fixed EOS and $m_B^2$, the fundamental nodeless zero-mode condition determines the critical coupling $\xi_{\rm crit}$ as a function of the central pressure $\bar p_c$, denoted by $\Xi(\bar p_c;m_B^2)$,
\begin{eqnarray}
	\xi_{\rm crit}=\Xi(\bar p_c;m_B^2),\qquad
	\Xi(\bar p_{L,R};m_B^2)=\xi.
\label{eq:Xi_definition}
\end{eqnarray}
For a given $\xi$, the horizontal line $\xi_{\rm crit}=\xi$ may intersect the critical curve at two points. We denote the lower and higher central pressures at these intersections by $\bar p_L$ and $\bar p_R$, respectively.

Multiplying Eq.~(\ref{eq:zero_mode_selfadjoint}) by $\Psi$ and integrating by parts over the full radial domain, and considering that the boundary term vanishes by regularity at the center and decay at infinity, we obtain
\begin{eqnarray}
	\xi_{\rm crit}=
	\frac{\displaystyle \int_0^\infty P_0(\Psi')^2 dr +2m_B^2\int_0^\infty W_0\Psi^2 dr}
	{\displaystyle 2\int_0^R W_0(\rho_0-3p_0)\Psi^2 dr}.
\label{eq:rayleigh_main}
\end{eqnarray}
Evaluated on the critical zero mode, this identity provides a consistency check on the numerical solution. Its numerator contains the gradient and mass contributions, while the denominator measures the overlap with the GR curvature source. The gradient and mass integrals include the decaying exterior field, whereas the curvature-source integral is restricted to the stellar interior. A larger bare mass increases the explicit mass contribution, although the critical eigenfunction also changes with $m_B^2$. Massive scalarization models have likewise examined the role of field mass in the existence and exterior behavior of nontrivial solutions \cite{Ramazanoglu2016SpontaneousScalarization}.

\begin{figure}[!t]
\centering
\includegraphics[width=\columnwidth]{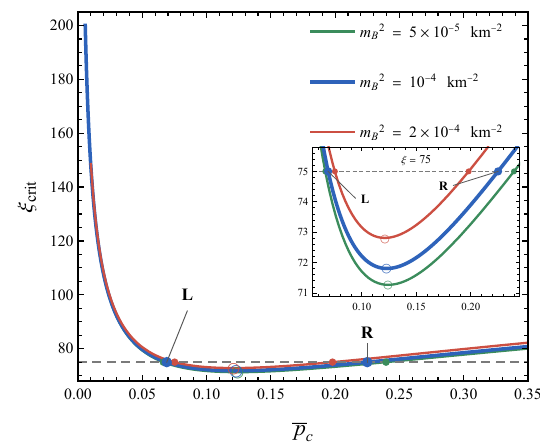}
\caption{Critical coupling $\xi_{\rm crit}$ as a function of the dimensionless central pressure $\bar p_c$ for nodeless static zero modes on GR stellar backgrounds with the APR4 EOS. The three curves correspond to $m_B^2=5\times10^{-5},\,10^{-4}$, and $2\times10^{-4}\,\mathrm{km}^{-2}$. Open circles mark the minima, and filled circles indicate the intersections with the horizontal dashed line $\xi=75$. The inset enlarges the region around the minima. For the benchmark $m_B^2=10^{-4}\,\mathrm{km}^{-2}$, L and R denote the predicted endpoints of the nontrivial branch at lower and higher central pressures, respectively.}
\label{fig:zero_mode_boundary}
\end{figure}

Fig.~\ref{fig:zero_mode_boundary} shows that the fundamental critical boundary is U-shaped for the three masses considered. Consequently, a fixed coupling such as $\xi=75$ can intersect the boundary twice. As $m_B^2$ increases, the minimum critical coupling rises and, at $\xi=75$, the pressure interval between the two intersections narrows. This numerical trend is consistent with the mass contribution in Eq.~(\ref{eq:rayleigh_main}). We then use the two intersections of the benchmark curve to examine whether they are connected by a nontrivial branch in the full nonlinear system.

\subsection{Weakly nonlinear behavior near a simple endpoint}
\label{subsec:weak_nonlinear}

Related studies of scalarized neutron stars have examined critical scaling near continuous transitions \cite{MunizOrtizMendes2025} and obtained nonlinear expansion coefficients from perturbation theory \cite{OzinanUnluturkRamazanoglu2026}. Neutron-star configurations with a massive, self-interacting scalar field have also been investigated \cite{Staykov2018StaticAnd}. The general mathematical framework of bifurcation from simple eigenvalues is discussed in Ref.~\cite{CrandallRabinowitz1971}.

The action is invariant under $B_{\mu\nu}\to-B_{\mu\nu}$. The two-form field is therefore odd in the small amplitude $u_1$, whereas the metric and fluid backreaction begin at second order. At cubic order in $u_1$, the Fredholm solvability condition \cite{Holmes2013Perturbation,OzinanUnluturkRamazanoglu2026} yields the local normal form
\begin{eqnarray}
	0=u_1\left[A_{\bar p}(\bar p_c-\bar p_*)+B u_1^2+\cdots\right].
\label{eq:normal_form_main}
\end{eqnarray}
Here $\bar p_*$ is the central pressure at a simple zero-mode endpoint, and $B$ includes the cubic field contribution and the second-order backreaction. Projection of the differentiated zero-mode equation gives $A_{\bar p}=I_{\rm curv}\,\Xi_{,\bar p}(\bar p_*)$, where $\Xi_{,\bar p}\equiv\partial\Xi/\partial\bar p_c$ at fixed $m_B^2$ and
$I_{\rm curv}=2\int_0^R W_0(\rho_0-3p_0)\Psi^2\,\dd r$. For a simple endpoint with $A_{\bar p}\ne 0$ and $B\ne 0$, Eq.~(\ref{eq:normal_form_main}) implies $u_1^2\propto|\bar p_c-\bar p_*|$ on the nontrivial branch, or equivalently the square-root growth of $|u_1|$.

For the low-pressure endpoint, we write
\begin{eqnarray}
\begin{aligned}u_1^2 & = C_L(\bar p_c-\bar p_L)
+\Ord[(\bar p_c-\bar p_L)^2],\\
C_L^{\rm theory} & =
-\frac{I_{\rm curv,L}\,\Xi_{,\bar p}(\bar p_L)}{B_L},
\end{aligned}
\label{eq:left_scaling_main}
\end{eqnarray}
while at the high-pressure endpoint,
\begin{eqnarray}
\begin{aligned}u_1^2 & = C_R(\bar p_R-\bar p_c)
+\Ord[(\bar p_R-\bar p_c)^2],\\
C_R^{\rm theory} & =
\frac{I_{\rm curv,R}\,\Xi_{,\bar p}(\bar p_R)}{B_R}.
\end{aligned}
\label{eq:right_scaling_main}
\end{eqnarray}
The pressure offsets in Eqs.~(\ref{eq:left_scaling_main}) and (\ref{eq:right_scaling_main}) are defined toward the interior of the nontrivial branch, so that both $C_L$ and $C_R$ are positive for the branch considered here. Appendix~\ref{app:weak_nonlinear} gives the second-order equations and the evaluation of $B$, including the moving-surface terms. The exterior contribution must be included, since the massive zero mode does not vanish at the fluid surface.

\subsection{Comparison with nonlinear solutions at $\xi=75$}
\label{subsec:xi75_closure}

\begin{figure*}[!t]
\centering
\includegraphics[width=0.965\textwidth]{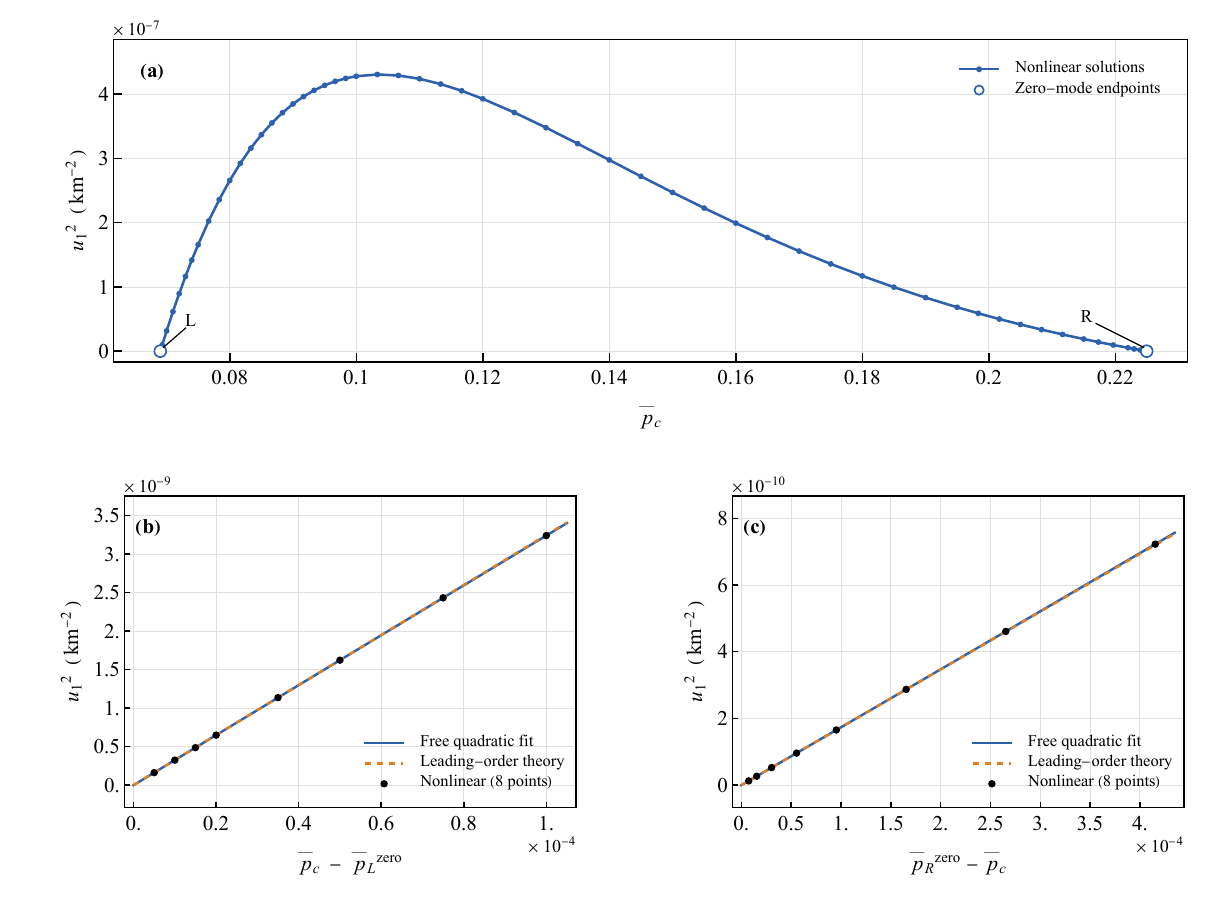}
\caption{Nonlinear branch and endpoint fits for APR4 at $\xi=75$, with $m_B^2=10^{-4}\,{\rm km}^{-2}$ and $\beta=1\,{\rm km}^{-2}$. Panel (a) shows $u_1^2$ along the full nonlinear branch; $L$ and $R$ mark the low- and high-pressure zero-mode endpoints. Panels (b) and (c) show the endpoint variables $u_1^2$ as functions of $\Delta\bar p_L=\bar p_c-\bar p_L^{\rm zero}$ and $\Delta\bar p_R=\bar p_R^{\rm zero}-\bar p_c$ in the main fitting windows. Black points are full nonlinear solutions, blue solid curves are the adopted free quadratic fits, and orange dashed curves show the leading-order weakly nonlinear predictions. Both endpoint fits use eight nonlinear shooting points. The squared central amplitude $u_1^2$ is in ${\rm km}^{-2}$.}
\label{fig:xi75_closure}
\end{figure*}

We compare these predictions with an independently computed full nonlinear APR4 branch at $\xi=75$, $m_B^2=10^{-4}\,{\rm km}^{-2}$, and $\beta=1\,{\rm km}^{-2}$. The two zero-mode intersections occur near $\bar p_L\simeq0.069$ and $\bar p_R\simeq0.225$. Fig.~\ref{fig:xi75_closure}(a) shows that $u_1^2$ becomes nonzero between the two zero-mode intersections and approaches zero near both endpoints. Panels (b) and (c) show quadratic fits to the nonlinear data near each endpoint, with the endpoint pressures determined independently of the zero-mode predictions. The nonlinear solutions trace a continuous branch connecting the two zero-mode endpoints.

The zero-mode and independently extrapolated nonlinear endpoint pressures differ by less than $10^{-10}$ in $\bar p_c$. Table~\ref{tab:xi75_slopes_main} lists these endpoint differences and compares the weakly nonlinear predictions for $C_L$ and $C_R$ with the corresponding slopes extracted from local quadratic fits. The relative differences between the theoretical and fitted slopes are below $10^{-5}$ in both endpoint windows.

\begin{table*}[!t]
\caption{{Comparison of the predicted endpoint pressures and amplitude slopes with nonlinear results for the APR4 benchmark at $\xi=75$. The endpoint pressures and their absolute differences $\Delta\bar p_*=|\bar p_*^{\rm NL}-\bar p_*^{\rm zero}|$ are dimensionless. The slopes $C^{\rm theory}$ and $C^{\rm NL}$ are given in $\mathrm{km}^{-2}$, with their relative difference defined as $\delta_C=|C^{\rm NL}-C^{\rm theory}|/|C^{\rm theory}|$.}}
\label{tab:xi75_slopes_main}
\begin{ruledtabular}
\begin{tabular}{cccccc}
Endpoint & $\bar p_*^{\rm zero}$ & $\Delta\bar p_*$ & $C^{\rm theory}$ & $C^{\rm NL}$ & $\delta_C$ \\
\hline
$L$ & $0.06901756$ & $2.86\times10^{-11}$ & $3.2478857\times10^{-5}$ & $3.2478719\times10^{-5}$ & $4.25\times10^{-6}$ \\
$R$ & $0.22496540$ & $4.00\times10^{-11}$ & $1.7323620\times10^{-6}$ & $1.7323486\times10^{-6}$ & $7.74\times10^{-6}$ \\
\end{tabular}
\end{ruledtabular}
\end{table*}

Together, these comparisons give a consistent static picture: the zero-mode problem identifies the two candidate endpoints, full nonlinear shooting traces a branch between them, and the weakly nonlinear calculation predicts its local amplitude growth.

\section{Conclusion}
\label{sec:conclusion}

Using the APR4 EOS, we constructed static, spherically symmetric neutron-star equilibria with a massive two-form field nonminimally coupled to curvature. In the purely magnetic configurations studied here, the field extends beyond the stellar surface and decays to zero at spatial infinity. For $\xi=100,150,200$, the maximum equilibrium
mass on each nontrivial branch is slightly higher than the GR value. Across these couplings, the maximum mass increases with $\xi$, while the corresponding central pressure decreases. For $\xi=75$, the mass--radius curve remains close to the GR sequence throughout the nontrivial branch, even though the stars on this branch carry a nonzero two-form field.

To locate the points where the nontrivial branch meets the GR sequence, we solved for nodeless static zero modes on GR stellar backgrounds. For each of the three bare masses considered, the critical coupling $\xi_{\rm crit}$ first decreases and then increases with central pressure. At fixed $\xi=75$, each critical curve yields two candidate endpoints. As the bare mass increases, the minimum critical coupling rises and the central-pressure interval between the two endpoints narrows. For the benchmark model with $m_B^2=10^{-4}\,\mathrm{km}^{-2}$ and $\beta=1\,\mathrm{km}^{-2}$, independent nonlinear shooting shows that a nontrivial branch bifurcates from the GR sequence at $\bar p_L\simeq0.0690$ and rejoins it at $\bar p_R\simeq0.2250$. Both endpoint pressures
agree with the zero-mode predictions.

Near each nondegenerate endpoint, the weakly nonlinear expansion gives $u_1^2\propto|\bar p_c-\bar p_*|$, where $\bar p_*$ is the central pressure at that endpoint. The central
field amplitude $|u_1|$ therefore obeys a square-root scaling law. The predicted slopes include the second-order backreaction of the metric and fluid and the contribution from the decaying exterior field. At both endpoints, the predicted slopes agree well with those obtained from independent local fits to the nonlinear solutions.

These results reveal the equilibrium branch structure associated with spontaneous tensorization in a curvature-coupled two-form model. Stars can support a nonzero two-form field even when the field vanishes at infinity. In our benchmark model, these configurations form a branch that joins the GR sequence continuously at two distinct central pressures, although its mass--radius relation remains close to that of GR throughout. The equilibrium branch structure can thus reveal the influence of an additional field even when its effect on stellar masses and radii is small. An open dynamical question is whether a GR star can lose stability at either endpoint and evolve toward the nontrivial branch.

\acknowledgments
This work was partially supported by the National Natural Science Foundation of
China under Grants No. 12375046 and No. 12035005.

\appendix

\section{Regular center expansion}
\label{app:center}

We give the regular center expansion used to initialize the numerical integration. Near $r=0$,
\begin{eqnarray}
	\lambda(r) \eqn \lambda_2r^2+\Ord(r^4), \\
	\nu(r) \eqn \nu_c+\nu_2r^2+\Ord(r^4), \\
	p(r) \eqn p_c+p_2r^2+\Ord(r^4), \\
	u(r) \eqn u_1r+u_3r^3+\Ord(r^5).
\end{eqnarray}
With $\rho_c=\rho(p_c)$, substitution into \eqs{eq:Ett}-\meq{eq:Econ} gives
\begin{eqnarray}
	\lambda_2 \eqn \frac{\kappa\rho_c+\frac92\kappa u_1^2+12\xi u_1^2}{6}, \\
	\nu_2 \eqn \frac{\kappa p_c+\frac92\kappa u_1^2+2\lambda_2-8\xi u_1^2}{4}, \\
	p_2 \eqn -(\rho_c+p_c)\nu_2,
\label{eq:center_coeffs_app}
\end{eqnarray}

And the Ricci scalar at the center is
\begin{eqnarray}
	R_c=\kappa(\rho_c-3p_c)+(36\xi-9\kappa)u_1^2
	=12(\lambda_2-\nu_2).
\label{eq:Rc_center_app}
\end{eqnarray}
The $\Ord(r^3)$ terms in the two-form \eq{eq:Etwoform} determine
\begin{eqnarray}
	u_3=-\frac{u_1}{10}
	\left[6(\nu_2-\lambda_2)-2m_B^2+\frac{2\xi}{\kappa}R_c\right].
\label{eq:u3_center_app}
\end{eqnarray}
The quartic self-interaction enters the two-form equation at $\Ord(r^5)$ and therefore does not contribute to $u_3$.

For numerical initialization, we set $\nu_c=0$. To the orders retained, the initial values at a small radius $r_{\rm start}>0$ are
\begin{eqnarray}
	p(r_{\rm start}) \eqn p_c-(\rho_c+p_c)\nu_2r_{\rm start}^2, \\
	m(r_{\rm start}) \eqn \lambda_2r_{\rm start}^3, \\
	\nu(r_{\rm start}) \eqn \nu_2r_{\rm start}^2, \\
	u(r_{\rm start}) \eqn u_1r_{\rm start}+u_3r_{\rm start}^3, \\
	w(r_{\rm start}) \eqn u_1+3u_3r_{\rm start}^2.
\label{eq:ignition_conditions}
\end{eqnarray}
The EOS quantities are expressed in the geometrized units specified in Appendix~\ref{app:numerics}. After the exterior integration, a constant shift of $\nu$ enforces the asymptotic normalization $\nu(\infty)=0$.

Substituting the center expansions into \eqs{eq:Ett}-\meq{eq:Etwoform}, we confirm that the algebraic system for $(\nu',\lambda',v'',R)$ is nonsingular at sufficiently small but nonzero radius.


\section{Asymptotic expansion of the exterior solution}
\label{app:asymptotic}

For the exterior asymptotic expansion, we use the notation
\begin{eqnarray}
	\mu=\sqrt{2m_B^2}, && \qquad M=m(\infty),	\non
	y=\mu M, && \qquad f=1-\frac{2M}{r}.
\end{eqnarray}
The decaying solution of the linearized exterior \eq{eq:schw_linear_u} has the large-$r$ expansion
\begin{eqnarray}
	u(r)=C_-e^{-\mu r}r^{-1-y}
	\left(1+\frac{a_1}{r}+\frac{a_2}{r^2}+\frac{a_3}{r^3}
	+\Ord(r^{-4})\right),	\non
\end{eqnarray}
with
\begin{align}
	a_1&=\frac{3y^2+y+2}{2\mu},\\
	a_2&=\frac{y(9y^3+16y^2+17y-6)}{8\mu^2},\\
	a_3&=\frac{M(1+y)}{48\mu^2}
	\Bigl(27y^4+90y^3\nonumber\\
	&\hspace{1.6cm}+109y^2-58y+24\Bigr).
\label{eq:a123}
\end{align}
Its logarithmic derivative is
\begin{eqnarray}
	\frac{u'}{u}
	=-\mu-\frac{1+y}{r}-\frac{a_1}{r^2}
	+\frac{a_1^2-2a_2}{r^3}+\Ord(r^{-4}),
\end{eqnarray}
where
\begin{eqnarray}
	a_1^2-2a_2=\frac{(1-y^2)(5y+2)}{2\mu^2}.
\end{eqnarray}
In the limit $M\to0$ at fixed $\mu$, the coefficients reduce to $a_1=1/\mu$ and $a_2=a_3=0$, recovering the flat-space decaying solution
\begin{eqnarray}
	u_{\rm flat,-}=A_-\frac{(\mu r+1)e^{-\mu r}}{r^2},
	\qquad	C_-=\mu A_-.
\end{eqnarray}
Thus the flat-space decaying mode used in the far-zone fitting basis is recovered directly from the finite-mass expansion.

The leading backreaction of the two-form field on the metric appears at quadratic order in the asymptotic amplitude $C_-$. The mass function and temporal metric potential behave as
\begin{eqnarray}
	m(r) \eqn M+C_-^2e^{-2\mu r}r^{-2y}
	\left(m_0+\frac{m_1}{r}+\Ord(r^{-2})\right),	\\
	\nu(r) \eqn \frac12\ln f+C_-^2e^{-2\mu r}r^{-2-2y}
	\left(n_0+\frac{n_1}{r}+\Ord(r^{-2})\right). \non
\end{eqnarray}
{Substituting these expansions into \eqs{eq:Ett} and \meq{eq:Err}, and retaining the quadratic terms in $C_-$, we obtain}
\begin{eqnarray}
	m_0 \eqn -\frac{\mu}{4}(\kappa+8\xi),	\non
	m_1 \eqn -\frac14\left[\kappa(3y^2+1)+24\xi(y^2+1)\right],	\non
	n_0 \eqn \frac{3\kappa}{8}-\xi,		\non
	n_1 \eqn \frac{\kappa(9y^2+4y-1)-8\xi(3y^2+2)}{8\mu}.
\label{eq:metric_coefficients}
\end{eqnarray}
Using $e^{-2\lambda}=1-2m/r$, the radial metric potential is
\begin{eqnarray}
	\lambda(r)=-\frac12\ln f
	+C_-^2e^{-2\mu r}r^{-1-2y}
	\left(\ell_0+\frac{\ell_1}{r}+\Ord(r^{-2})\right),	\non
\end{eqnarray}
where
\begin{align}
    \ell_0 &= -\frac{\mu}{4}(\kappa+8\xi),\\
    \ell_1 &= -\frac14\Bigl[\kappa(3y^2+2y+1)
    \nonumber\\
    &\qquad +8\xi(3y^2+2y+3)\Bigr].
\label{eq:lambda_coefficients}
\end{align}

Since the Schwarzschild background has $R=0$, the Ricci scalar generated by the two-form tail begins at quadratic order in the field amplitude. The curvature-coupling term $Rv$ therefore contributes only at cubic order and does not enter the linearized exterior equation.


\section{Units and numerical implementation}
\label{app:numerics}

{In geometric units, the length scale corresponding to one solar mass is}
\begin{eqnarray}
    R_0=1.47611166\,{\rm km}.
\label{eq:R0_unit}
\end{eqnarray}
The tabulated EOS variables $\bar p$ and $\bar e$ are dimensionless and are used only as EOS-table inputs. All stellar structure equations above are written in terms of the geometrized pressure $p$ and energy density $\rho$. Their conversion scale is fixed by
\begin{align}
e_0&=0.0030063788\,M_\odot\,{\rm km}^{-3},\nonumber\\
\rho_0^{\rm geo}\equiv R_0e_0
&=0.004437750801\,{\rm km}^{-2}.
\label{eq:e0_unit}
\end{align}
Consequently,
\be
p_{\rm geo}=\rho_0^{\rm geo}\bar p,
\qquad
\rho_{\rm geo}=\rho_0^{\rm geo}\bar e(\bar p).
\label{eq:eos_units}
\ee
Here $p_{\rm geo}$ and $\rho_{\rm geo}$ denote the geometrized quantities $p$ and $\rho$ used in the field equations; the subscript is omitted elsewhere. The central pressure used to label the stellar sequences is the dimensionless quantity $\bar p_c$. The radial coordinate $r$ and the mass function $m(r)$ are measured in kilometers, with
\be
\frac{M}{M_\odot}=\frac{m(\infty)}{R_0}.
\label{eq:mass_conversion}
\ee

In the field normalization adopted here, $u=v/r^2$ and $X=2u^2$ are dimensionless. It follows that
\begin{align}
[v]&={\rm km}^2,
&
[w]=[u_1]&={\rm km}^{-1},
\nonumber\\
[\xi]&=1,
&
[m_B^2]=[\beta]&={\rm km}^{-2}.
\label{eq:field_dimensions}
\end{align}

The three-column EOS table $\{\bar p,\bar e,\dd\bar e/\dd\bar p\}$ is generated from the AP4 analytical representation of G\"ung\"or and Ek\c{s}i \cite{GungorEksi2011}. For the nonlinear APR4 equilibrium sequences, the first two columns provide $\bar e$ as a function of $\bar p$. Duplicate pressure entries are removed, the table is ordered by pressure, and first-order Hermite interpolation is used to evaluate $\bar e(\bar p)$. In these shooting implementations, EOS arguments are restricted to the tabulated pressure interval; the fluid integration is stopped at a small positive surface-pressure tolerance and the region outside the numerical surface is treated as vacuum. This finite stopping pressure approximates the exact surface condition $p_{\rm in}(R)=0$.

The numerical integration is initialized at
$r_{\rm start}=5\times10^{-4}\,{\rm km}$
using the regular center expansion of Appendix~\ref{app:center}. The full nonlinear equilibrium solutions are evolved in strict vacuum to a radius sufficiently large for the asymptotic behavior to be established; $500\,{\rm km}$ is used as the reference outer radius for the profile calculations and is extended when necessary. For the zero-mode problem, the purely decaying finite-mass Schwarzschild subspace is propagated inward through its logarithmic derivative and imposed directly at the stellar surface. Weakly nonlinear full-space integrals are continued through the exterior until the exponentially decaying tail is numerically converged.

\section{{Weakly nonlinear expansion and numerical verification}}
\label{app:weak_nonlinear}

This appendix collects the second-order equations and matching conditions needed to evaluate the cubic solvability coefficient $B$ used in Sec.~\ref{subsec:weak_nonlinear}. Let $R_*$ and $M_*$ denote the radius and mass of the critical GR star, and define
\be
f_0=1-\frac{2m_0}{r},\qquad
\Phi=\frac{\Psi}{r^2},\qquad
X_2=\frac{2\Psi^2}{r^4}=2\Phi^2.
\label{eq:app_weak_defs}
\ee
We also use
\be
P_0=\frac{e^{\nu_0-\lambda_0}}{r^2},\qquad
W_0=\frac{e^{\nu_0+\lambda_0}}{r^2},\qquad
Q_0=2m_B^2-\frac{2\xi}{\kappa}\mathcal{R}_0.
\label{eq:app_PWQ}
\ee
At fixed central pressure $\bar p_c=\bar p_*$, let $a=u_1$ be the small
amplitude introduced in Sec.~\ref{subsec:zero_mode}. We expand the fields as
\begin{align}
m(r)&=m_0(r)+a^2m_2(r)+\Ord(a^4),\nonumber\\
\nu(r)&=\nu_0(r)+a^2\nu_2(r)+\Ord(a^4),\nonumber\\
\lambda(r)&=\lambda_0(r)+a^2\lambda_2(r)+\Ord(a^4),\nonumber\\
p(r)&=p_0(r)+a^2\pi_2(r)+\Ord(a^4),\nonumber\\
\rho(r)&=\rho_0(r)+a^2\rho_2(r)+\Ord(a^4),\nonumber\\
\mathcal{R}(r)&=\mathcal{R}_0(r)+a^2R_2(r)+\Ord(a^4).
\label{eq:second_order_expansions}
\end{align}
Here $\mathcal{R}$ denotes the Ricci scalar, to distinguish it from
the stellar radius $R$. The functions $\nu_2(r)$ and $\lambda_2(r)$
are second-order radial perturbations, distinct from the constant
center-expansion coefficients with the same subscripts in
Appendix~\ref{app:center}. Likewise, $m_0(r)$ is the background GR
mass function and is unrelated to the far-zone coefficient $m_0$
in Appendix~\ref{app:asymptotic}. The pressure perturbation is $\pi_2$,
while $\rho_2$ and $R_2$ denote the energy-density and Ricci-scalar
perturbations. The fluid enthalpy perturbation $H_2(r)$ introduced below
obeys $H_2(0)=0$ at fixed central pressure; it is distinct from the
three-form invariant $H^2$.

In this notation, the cubic Fredholm coefficient is
\begin{align}
B={}&\int_0^\infty P_0(\nu_2-\lambda_2)(\Psi')^2\,\dd r
\nonumber\\
&+\int_0^\infty W_0\left[(\nu_2+\lambda_2)Q_0
-\frac{2\xi}{\kappa}R_2\right]\Psi^2\,\dd r
\nonumber\\
&+4\beta\int_0^\infty W_0\frac{\Psi^4}{r^4}\,\dd r.
\label{eq:B_coefficient_app}
\end{align}
We use the enthalpy perturbation $H_2$, for which
\be
\begin{aligned}
\pi_2&=(\rho_0+p_0)H_2,\qquad
\rho_2=\chi(\rho_0+p_0)H_2,\\
\chi&=\left.\frac{\dd\rho}{\dd p}\right|_{p_0}.
\end{aligned}
\label{eq:H2_defs}
\ee
The radial metric perturbation is related to the mass perturbation by
\be
\lambda_2=\frac{m_2}{rf_0}.
\label{eq:lambda2_mass}
\ee

\subsection{Interior second-order system}

At fixed critical central pressure, the normalized zero mode sources the linear inhomogeneous system
\begin{align}
m_2'={}&\frac{\kappa r^2}{2}\chi(\rho_0+p_0)H_2
+\frac{\xi r^2f_0}{2}
\left[X_2''+\left(\frac2r-\lambda_0'\right)X_2'\right]
\nonumber\\
&-\frac{\xi\kappa r^2}{2}\rho_0X_2
+\frac{\kappa f_0}{4r^2}(\Psi')^2
+\frac{\kappa m_B^2}{2r^2}\Psi^2,
\label{eq:m2_interior_app}
\end{align}
\begin{align}
\nu_2'={}&\frac{1+\kappa p_0r^2}{r^2f_0^2}m_2
+\frac{\kappa r}{2f_0}(\rho_0+p_0)H_2
-\frac{\xi\kappa rp_0}{2f_0}X_2
\nonumber\\
&-\frac{\xi r}{2}\left(\nu_0'+\frac2r\right)X_2'
-\frac{\kappa m_B^2}{2r^3f_0}\Psi^2
+\frac{\kappa}{4r^3}(\Psi')^2,
\label{eq:nu2_interior_app}
\end{align}
with
\be
H_2'=-\nu_2'.
\label{eq:H2_interior_app}
\ee
The corresponding Ricci-scalar coefficient is
\begin{align}
R_2={}&\xi X_2\mathcal{R}_0
+3\xi f_0\left[X_2''+
\left(\nu_0'-\lambda_0'+\frac2r\right)X_2'\right]
\nonumber\\
&-\kappa\left[(3-\chi)(\rho_0+p_0)H_2
+f_0\frac{(\Psi')^2}{r^4}\right].
\label{eq:R2_interior_app}
\end{align}
The regular center conditions are
\begin{align}
m_2&=\left(\frac{3\kappa}{4}+2\xi\right)r^3+\Ord(r^5),
\nonumber\\
\nu_2&=\nu_{2c}^{(0)}+
\left(\frac{3\kappa}{2}-\xi\right)r^2+\Ord(r^4),
\nonumber\\
H_2&=-\left(\frac{3\kappa}{2}-\xi\right)r^2+\Ord(r^4).
\label{eq:second_order_center_app}
\end{align}

\subsection{Moving surface and strict-vacuum exterior}

Writing the perturbed stellar radius as
\be
R=R_*+a^2\Delta R_2+\Ord(a^4),
\ee
the enthalpy surface condition gives
\be
\Delta R_2=\frac{H_2(R_*)}{\nu_0'(R_*)}.
\label{eq:deltaR2_app}
\ee
For a standard neutron-star EOS with vanishing surface density, the second-order mass and temporal metric perturbations are continuous across the surface and the moving-boundary contribution to the cubic coefficient vanishes,
\be
B_{\rm surf}=0.
\label{eq:Bsurf_zero_app}
\ee
For a self-bound EOS with nonzero surface density, this term must instead be retained.

Outside the star, $p_0=\rho_0=\mathcal{R}_0=0$ and $f=1-2M_*/r$. The two-form zero mode is still nonzero. The second-order exterior system is
\begin{align}
m_2'={}&\frac{\xi r^2f}{2}
\left[X_2''+\left(\frac2r-\lambda_0'\right)X_2'\right]
+\frac{\kappa f}{4r^2}(\Psi')^2\nonumber\\
&+\frac{\kappa m_B^2}{2r^2}\Psi^2,
\label{eq:m2_exterior_app}
\end{align}
\begin{align}
\nu_2'={}&\frac{m_2}{r^2f^2}
-\frac{\xi r}{2}\left(\nu_0'+\frac2r\right)X_2'
-\frac{\kappa m_B^2}{2r^3f}\Psi^2
+\frac{\kappa}{4r^3}(\Psi')^2,
\label{eq:nu2_exterior_app}
\end{align}
and
\be
R_2=3\xi f\left[X_2''+
\left(\nu_0'-\lambda_0'+\frac2r\right)X_2'\right]
-\kappa f\frac{(\Psi')^2}{r^4}.
\label{eq:R2_exterior_app}
\ee
Because $\Psi$ has a Yukawa/Thom\'e tail, all exterior contributions to $B$ converge exponentially. We therefore write
\be
B=B_{\rm int}+B_{\rm ext}+B_{\rm surf}.
\label{eq:B_decomposition_app}
\ee
For the APR4 benchmark, the zero-surface-density limit gives $B_{\rm surf}=0$. The exterior contribution $B_{\rm ext}$ is retained because the massive zero mode does not vanish at the stellar surface.

The additive second-order time-normalization freedom $\nu_2\to\nu_2+C_t$ leaves $B$ invariant. Indeed, its change is proportional to
\be
\int_0^\infty P_0(\Psi')^2\,\dd r+
\int_0^\infty W_0Q_0\Psi^2\,\dd r=0,
\label{eq:gauge_B_identity}
\ee
which is just the zero-mode equation projected onto $\Psi$.

\subsection{Endpoint fits and numerical checks at \texorpdfstring{$\xi=75$}{xi=75}}

For the nonlinear comparison, the endpoint data for $u_1^2$ are fitted locally as functions of $\bar p_c$ with free quadratic polynomials in the endpoint variable $\Delta\bar p$ used in Fig.~\ref{fig:xi75_closure}. We adopt the eight closest accepted nonlinear shooting points at each endpoint, using three free polynomial coefficients. Each fit determines both the nonlinear endpoint from $u_1^2=0$ and the local slope $C^{\rm NL}$ from the derivative at the fitted root. Varying the fitting window from four through eight points gives relative slope differences ranging from $2.71\times10^{-6}$ to $4.25\times10^{-6}$ on the left and from approximately $4\times10^{-6}$ to $8\times10^{-6}$ on the right. Wider right-end windows show a gradual drift consistent with increasing higher-order contributions. Table~\ref{tab:xi75_slopes_main} reports the adopted eight-point results. The listed endpoint separations quantify the agreement between zero-mode and nonlinear-fit estimates; they are not, by themselves, bounds on the absolute numerical error.

The endpoint derivative calculation uses the same dimensionless central-pressure variable $\bar p_c$ as the nonlinear amplitude fit. At the high-pressure endpoint $R$, two independent five-point stencils give
{
\begin{align}
\Xi_{,\bar p}^{(1)}&=45.4128174106,
\nonumber\\
\Xi_{,\bar p}^{(2)}&=45.4128175735,
\end{align}}
with a relative difference of $3.59\times10^{-9}$. The zero-mode eigenfunction is nodeless in both the 1600-point and the 3200-point calculations, and the Rayleigh identity gives
\be
\xi_{\rm Rayleigh}=75.0000000022168.
\ee

\end{document}